\documentclass[intlimits,twoside,a4paper]{article}

\usepackage[cp1251]{inputenc}
\usepackage[eqsecnum]{cmpj3}

\issue{2026}{29}{4}{43302}
\doinumber{10.5488/CMP.29.43302}
\title[Inducing maximal initial post-measurement coherence]
{Inducing maximal initial post-measurement coherence at an arbitrary time in the qubit dynamics of a purely dephasing model
}
\author[F. Giraldi]{F. Giraldi\orcid{0000-0002-9060-3475}\refaddr{ label1,
label2}\thanks{Email: 
\email{filippo.giraldi@uninettunouniversity.net}
}}
\addresses{
\addr{label1} Section of Mathematics, International Telematic University Uninettuno, via San Martino della Battaglia 44, 00185 Rome, Italy
\addr{label2} Discipline of Physics, School of Agriculture and Science,
University of KwaZulu-Natal, Westville Campus, Durban 4000, South Africa
}

\date{Received 04 September 2026; revised 28 September 2026; accepted 06 October 2026; published 30~December~2026}

\begin{document}

\maketitle

\begin{abstract}
Initial-state nonselective preparation measurements are determined such that the magnitude of the initial post-measurement coherence term appears once, at least, in the time evolution of the coherence term of the reduced density matrix of a qubit that interacts with a thermal bath according to a purely dephasing model. The maximal value of the initial magnitude under study is approached in the time evolution of the coherence term once, at least, in ohmic-like coupling regimes, at low temperature, by performing special nonselective preparation measurements; one event of the same kind, at most, is induced at an arbitrarily chosen time instant of the typical time scale of the system, at low temperature, by engineering purely ohmic spectral density with exponential cutoff and sufficiently small cutoff frequency, and adopting proper initial-state nonselective preparation measurements. 

\printkeywords
\end{abstract}

\section{Introduction}
\label{1}

Protecting qubit coherence against the detrimental effect of the external environment is a basal issue that concerns the whole quantum information processing \cite{BP,Weiss,LeggettRMP1987,DV1995,MPZ2000}. Usually, qubit coherence is ultimately lost due to the unavoidable interaction with the external environment. However, temporary increasing behaviors of coherence occasionally appear in the qubit dynamics \cite{BP,M0,M1,M2,M3,M4,GM0,GM1,GM2}. Consider a qubit interacting with a bosonic environment according to a purely dephasing model \cite{BP,RH1,U1995}. The time evolution of the coherence term of the reduced density matrix of the qubit is largely influenced by the preparation measurement of the initial state \cite{BP,measure,measure2,measure3}. In fact, let the initial state of the qubit be prepared from the thermal state of the whole system by performing a selective or nonselective measurement~\cite{BP,measure,measure2,measure3,measure4,measure5,M0,M1,M2,M3,M4}. The initial post-measurement state of the qubit results to be pure if selective preparation measurements are adopted. Instead, the whole system is prepared in a mixed state if initial state nonselective preparation measurements are chosen. Usually, selective preparation measurements tend to enhance the decoherence process of the qubit. Instead, special nonselective preparation measurements significantly increase qubit coherence over short and intermediate times \cite{M0,M1,M2,M3,M4,GM0,GM1,GM2}. Furthermore, increasing or decreasing behaviors of coherence appear over short times by choosing proper initial-state nonselective preparation measurements~\cite{GM0}.

 The time evolution of a qubit interacting with a thermal bath according to a purely dephasing model exhibits decoherence-recoherence processes: the magnitude of the coherence term of the reduced density matrix of the qubit decreases, vanishes and increases, again \cite{M0,DRZ,M4,GM1,LV15,DGL13}. Recently, decoherence-recoherence times and the maximum values of the recoherence increments are analyzed in reference~\cite{M4} as functions of the bath parameters by adopting special kinds of initial-state nonselective preparation measurements. The number of decoherence-recoherence processes appearing in qubit dynamics is largely influenced by the initial-state preparation measurement and by the coupling between the qubit and the thermal bath. In fact, the number of decoherence-recoherence processes is infinite if the spectral density~(SD) is sub-ohmic at low frequencies, or if it is ohmic and properly perturbed. The SD is a function that characterizes the coupling between the qubit and the bosonic environment \cite{BP,Weiss,LeggettRMP1987,M0,M1,M2,M3,M4,GSD1,GSD2}. The number of decoherence-recoherence processes is finite if the SD is super-ohmic, perturbed super-ohmic, or ohmic at low frequencies \cite{GSD1,GSD2}. The above-described decoherence-recoherence processes appear if the initial-state is prepared with special nonselective measurement schemes \cite{GM1}.

According to the above-described scenario, the engineering of the SD of the system and the choice of special nonselective preparation measurements induce many properties in the dynamics of a qubit that concern the appearance, the increase and the preservation of quantum coherence in a purely dephasing model. Here, we intend to continue the above-described line of research and determine conditions such that the magnitude of the post-measurement coherence term of the reduced density matrix of the qubit appears, again, in the time evolution of the coherence term; this property ensures that the initial coherence appears, again, at another instant of the time evolution. 

The paper is organized as follows. Section \ref{2} is devoted to the description of the purely dephasing model, the preparation measurement of the initial state of the qubit, and the class of SDs under study. In section \ref{3}, we determine the initial state nonselective preparation measurements such that the magnitude of the initial post-measurement coherence term appears again in the time evolution. In section \ref{4}, we discuss the appearance of the maximal magnitude of the initial post-measurement coherence term in the time evolution. In section \ref{5}, we determine the time instant of the above-described appearance in the case where the SD is purely ohmic at low frequencies with an exponential high-frequency cutoff. Summary of the results and conclusions are provided in section \ref{6}. Details of the demonstrations of the present results are reported in the Appendix.

\section{The model
} \label{2}

The purely dephasing model under study is characterized by a qubit that is linearly coupled to a bosonic environment \cite{BP,LeggettRMP1987,M0,M1,M2,M3}. The Hamiltonian $H$ is given by the form $H=H_S+H_{SE}+H_E$, with
\begin{equation}
\hspace{-3em}H_S= \frac{\omega_0}{2} \sigma_z, \hspace{1em} H_{E}= \sum_k \omega_k b^{\dagger}_k b_k, \hspace{1em} H_{SE}=\sigma_z \otimes\sum_k \left(\gamma_k b_k+\gamma^{\ast}_k b^{\dagger}_k\right).
 \label{H}
\end{equation}
The operator $H_S$ is the microscopic Hamiltonian of the qubit and acts on the corresponding Hilbert space~$\mathcal{H}_S$. The operator $\sigma_z$ represents the component of the Pauli spin operator in the direction given by the unit vector $\hat{z}$ \cite{LeggettRMP1987}. The ground state of the Hamiltonian $H_S$ of the qubit is the ket $|0\rangle$, while the ket $|1\rangle$ is the excited state, and $\omega_0$ is the transition frequency, or, equivalently, the energy difference between the two eigenstates. The operator $H_E$ is the Hamiltonian of the bosonic environment and acts on the corresponding Hilbert space $\mathcal{H}_E$. The natural index $k$ runs over the bosonic modes. For every value of the index $k$, the parameter $\omega_k$ is the frequency of the $k$th mode, while $b^{\dagger}_k$ and $b_k$ are the creation and annihilation operator of the same mode, respectively; these operators act on the Hilbert space of the $k$th bosonic mode. The form $H_{SE}$ of the Hamiltonian mimics the linear interaction between the qubit and the bosonic environment. For every value of the index $k$, the constant $\gamma_k$ quantifies the coupling between the qubit and the $k$th bosonic mode. The Planck constant $\hbar$ and the Boltzmann constant $k_{\rm B}$ are equal to unity, $\hbar=k_{\rm B}=1$, in the present system of units.

\subsection{Preparation measurements
} \label{21}

Initial-state nonselective and selective preparation measurements are introduced below, for the sake of clarity and completeness, by following reference~\cite{M0}. Let the whole system be initially set in a thermal state at temperature $T$; the density matrix is $\exp\left(-H/T\right)/Z_0$, where $Z_0$ is the corresponding normalization constant. The qubit and the thermal bath are initially correlated in the present condition. Let an observable with discrete and nondegenerate spectrum be measured. The measurement process induces the whole system in the following quantum state: $\sum_j O_j 
\exp\left(-H/T\right)O^{\dagger}_j/Z_0$. For every value of the index $j$, the operator $O_j$ mimics the $j$th outcome of the measurement and acts on the Hilbert space of the open system as follows, $O_j= \left|\varphi_j\rangle\langle\psi_j\right|$. The state ket $|\varphi_j\rangle$ represents the effect of the measuring device over the state ket $|\psi_j\rangle$, that belongs to an orthonormal base of the Hilbert space of the open system. The following normalization condition, $\sum_j O^{\dagger}_j O_j =I$, holds, where $I$ is the identity operator. For the probability distribution $p_j$ that the measure of the observable provides, the $j$th outcome is given by the following trace operation over the Hilbert space of the whole system: 
$$p_j=  \frac{1}{Z_0}\operatorname{Tr}\left\{    O^{\dagger}_j O_j\exp
\left(-\frac{H}{T}\right)\right\}.$$ 
Refer to \cite{M0} for details. 

Let the nonselective preparation measurement be performed over a qubit. The involved operators $O_1$ and $O_2$ are defined via the eigenstates of the Pauli spin operators as follows. Let $\sigma_{\hat{n}}$ be the component of the Pauli spin operator in the direction given by the three-dimensional unit vector $\hat{n}$. The general eigenstate $|\hat{n}\rangle$ of the spin operator $\sigma_{\hat{n}}$, with the eigenvalue $1$, is given by the form below,
$$|\hat{n}\rangle=\exp\left(-\ri
 \frac{\varphi}{2}\right)\cos \frac{\varrho}{2} |1\rangle+\exp\left(\ri
  \frac{\varphi}{2}\right)\sin  \frac{\varrho}{2} |0\rangle,$$
where $\varrho$ and $\varphi$ are the polar and the azimuth angle of the unit vector $\hat{n}$, respectively.
The kets $|\hat{n}\rangle$ and $|-\hat{n}\rangle$ are orthogonal and fulfill the following completeness condition: 
$$|\hat{n}\rangle\langle \hat{n}|
+|-\hat{n}\rangle\langle -\hat{n}|=I.$$ For every three-dimensional unit vector $\hat{n}$, the unitary operator $U\left(\hat{n}\right)$ acts on the kets $|1\rangle$ and $|0\rangle$ as follows,  $|\hat{n}\rangle= U \left(\hat{n}\right) |1\rangle$ and $|-\hat{n}\rangle= U \left(\hat{n}\right) |0\rangle$. The operators $O_1$ and $O_2$ are given by the following forms: $O_1=|\hat{n}_1\rangle\langle \hat{n}_0|$ and $O_2=|\hat{n}_2\rangle\langle -\hat{n}_0|$. The post-measurement states $|\hat{n}_1\rangle$ and $|\hat{n}_2\rangle$ represent the effect of the measuring device on the basis states $|\hat{n}_0\rangle$ and $|-\hat{n}_0\rangle$ and fulfill the following relations: $|\hat{n}_1\rangle= U \left(\hat{n}_1\right) |1\rangle$ and  $|\hat{n}_2\rangle= U \left(-\hat{n}_2\right) |0\rangle$. Refer to \cite{M0} for details.

The selective preparation measurement induces the open system in a pure state, $|\psi\rangle$, and the whole system in the following initial state:
\begin{eqnarray}
	\rho_{\rm tot}(0)=\frac{1}{Z_0^{\prime }}|\psi\rangle\langle\psi| \exp\left(-{H}/{T}\right)|\psi\rangle\langle\psi|.
	\label{rhoTOj}
\end{eqnarray}
The normalization constant $Z_0^{\prime }$ is evaluated by performing the following trace operation over the degrees of freedom of the external environment: $$Z_0^{\prime }=\operatorname{Tr_E} \langle\psi|\exp \left(-{H}/{T}\right)|\psi\rangle.$$ Refer to \cite{M0} for details.

At this stage, following reference~\cite{M0}, we describe how the preparation measurement influences the decoherence process of the qubit. The dynamics of the qubit is described by the reduced density matrix~$\rho(t)$ which is obtained by performing the trace operation of the density matrix of the whole system $\rho_{\rm tot}(t)$ over the degrees of freedom of the external environment,
\begin{eqnarray}
\rho(t)=\operatorname{Tr}_E\left\{\exp\left(-\ri
 H t\right) \rho_{\rm tot}(0)\exp\left(\ri
  H t\right)\right\}. \label{rhoSt}
\end{eqnarray}
The coherence between the state $|0\rangle$ and $|1\rangle$ of the qubit is given by the off-diagonal element of the reduced density matrix, $\rho_{0,1}(t)=\langle 0|\rho(t)|1\rangle=\langle \sigma_+(t)\rangle=\langle \sigma_-(t)\rangle^{\ast}=\rho_{1,0}^{\ast}(t)$. The operators $\sigma_+$ and $\sigma_-$ are derived from the Pauli operators $\sigma_x$ and $\sigma_y$ as follows, $\sigma_{\pm}=\left(\sigma_x\pm \ri
 \sigma_y\right)/2$. If the initial configuration is prepared via a selective measurement, the coherence term is given by the expression below \cite{M0},
\begin{eqnarray}
\rho_{0,1}(t)=\rho_{0,1}(0)
\exp\left\{\ri
 \left[\omega_0 t+\chi_{0,T}(t)\right]-\Xi_T(t)\right\}
\sqrt{1-a_{0,T} \sin^2 \left[\upsilon_0(t)\right]}. \label{sigmapmtselect}
\end{eqnarray}
The parameter $a_{0,T}$ is defined as below, 
\begin{eqnarray}
a_{0,T}=\frac{1-\langle \sigma_z(0)\rangle^2}{\left[\cosh\left(\omega_0/2T\right)-\langle\sigma_z(0)\rangle\sinh\left( \omega_0/2T\right)\right]^2}.\label{a0T}
\end{eqnarray}
The argument of the square root appearing in equation~(\ref{sigmapmtselect}) is nonnegative for all allowed values of the involved parameters. In fact, the parameter $a_{0,T}$ vanishes if $\langle \sigma_z(0)\rangle=\pm 1$, i.e., if  the qubit is initially in the state $|1\rangle$ or $|0\rangle$, and is positive and upper bounded by unity, $0<a_{0,T}\leqslant 1$, otherwise. The auxiliary function $\upsilon_0(t)$ is defined via the SD $J\left(\omega\right)$ by the following form:
\begin{eqnarray}
&&\upsilon_0(t)=\int_0^{\infty}  \frac{J\left(\omega\right)}{\omega^2}\sin\left(\omega t \right) \, \rd\omega,
 \label{upsilon0tdef}
\end{eqnarray}
for all $t \geqslant 0$. The SD is defined for a continuous distribution of frequency modes as below \cite{LeggettRMP1987,BP,M0,M1,M2,M3},
\begin{eqnarray}
	J\left(\omega\right)= 4 r \left(\omega\right) \left|\gamma\left(\omega\right)\right|^2,\label{SD}
\end{eqnarray}
for all $\omega > 0$, where $\omega$ is the mode frequency, and $r \left(\omega\right)$ is the density of modes of frequency $\omega$, while $\gamma\left(\omega\right)$ is the frequency dependent coupling function. The function $\Xi_T(t)$ is the dephasing factor and is defined in terms of the effective SD $J_T\left(\omega\right)$ as below,
\begin{eqnarray}
\Xi_T(t)=\int_{0}^{\infty}\frac{J_T\left(\omega\right)}{\omega^2} \left[1-\cos\left(\omega t\right)\right] \rd\omega, \label{XiTt}
\end{eqnarray}
for all $t \geqslant 0$. The effective SD $J_T\left(\omega\right)$ depends on the temperature $T$ as below,
\begin{eqnarray}
J_T\left(\omega\right)=J\left(\omega\right) \coth \frac{\omega}{2 T},\label{SDT}
\end{eqnarray}
for all $\omega > 0$. The time-dependent phase shift $\chi_{0,T}(t)$, appearing in equation~(\ref{sigmapmtselect}), is defined in terms of the auxiliary function $\upsilon_0(t)$ via the expression below \cite{M0},
\begin{eqnarray}
&&\tan \left(\chi_{0,T}(t)\right)=\frac{\sinh\left( \omega_0/2T\right)-\langle \sigma_z(0)\rangle\cosh\left( \omega_0/2T\right)}
{\cosh\left( \omega_0/2T\right)-\langle \sigma_z(0)\rangle\sinh\left( \omega_0/2T\right)} \tan \left[\upsilon_0(t)\right] , \label{chi_0tdef} 
\end{eqnarray}
for all $t\geqslant 0$. The additional terms $\exp\left\{\ri
 \left[\omega_0 t+\chi_{0,T}(t)\right]\right\}$ and $\sqrt{1-a_{0,T} \sin^2 \left[\upsilon_0(t)\right]}$ which appear in the right side of equation~(\ref{sigmapmtselect}), are due to the initial correlations that are created by the selective preparation measurements \cite{M0}.

Let the initial state of the qubit be prepared with a nonselective measurement \cite{M0,M1,M2}. Then, the evolution of the magnitude of the coherence term, $\left|\rho_{0,1}(t)\right|$, results to be
\begin{eqnarray}
&&\hspace{-2.5em}\left|\rho_{0,1}(t)\right|=\left|\rho_{0,1}(0)\right|
\exp\left[-\Xi_T(t)\right]  \sqrt{1-a_{1,T} \sin^2 \left[\upsilon_0(t)\right]+a_{2,T} \sin \left[2\upsilon_0(t)\right]},\label{rho01tNNselect}
\end{eqnarray}
for all $t\geqslant 0$. The form of the initial postmeasurement coherence term, $\rho_{0,1}(0)$, is determined by the nonselective preparation measurement via the polar angles $\vartheta_0$, $\vartheta_1$, $\vartheta_2$ and of the azimuth angles $\zeta_0$, $\zeta_1$, $\zeta_2$ that characterize the unit vectors $\hat{n}_0$, $\hat{n}_1$, $\hat{n}_2$, respectively,
\begin{eqnarray}
&&\hspace{-1.5em}\rho_{0,1}(0)=
\frac{\exp \left(\ri
	 \zeta_1\right)}{4 \cosh\left(\omega_0/2T\right)}\Bigg\{\sin \vartheta_1\left[\exp \left(\frac{\omega_0}{2T}\right) \sin^2 \frac{\vartheta_0}{2}+\exp\left(-\frac{\omega_0}{2T}\right)\cos^2 \frac{\vartheta_0}{2}\right] \nonumber \\
	 &&\hspace{2.5em}{}+
\exp \left(-\ri
 \zeta\right)\sin \vartheta_2
\left[\exp\left(\frac{\omega_0}{2T}\right)\cos^2 \frac{\vartheta_0}{2}+\exp\left(-\frac{\omega_0}{2T}\right)\sin^2 \frac{\vartheta_0}{2}\right]
\Bigg\}.  \label{rho01t0NNselect}
\end{eqnarray}
The angle $\zeta$ is defined as the difference of the azimuth angles $\zeta_1$ and $\zeta_2$, i.e., $\zeta=\zeta_1-\zeta_2$; this angle belongs to the interval $\left]-2\pi,2\pi\right[$ as $0\leqslant\zeta_j<2\piup$ for every $j=1,2$. The parameters $a_{1,T}$ and $a_{2,T}$, appearing in equation~(\ref{rho01tNNselect}), are given by 
the forms below, 
\begin{eqnarray}
a_{1,T}=1-\frac{N_{1,T}^2+N_{2}^2}{N_{0,T}^{2}}, \hspace{1em}a_{2,T}=\frac{N_2}{N_{0,T}}.
\label{a1a2def}
\end{eqnarray}
The constants $N_{0,T}$, $N_{1,T}$ and $N_{2}$ are determined by the properties of the nonselective measurement scheme via the polar angles $\vartheta_0$, $\vartheta_1$, $\vartheta_2$ and the azimuth angles $\zeta_0$, $\zeta_1$, $\zeta_2$ of the unit vectors $\hat{n}_0$, $\hat{n}_1$, $\hat{n}_2$, respectively, 
\begin{eqnarray}
&&\hspace{-3.5em}N_{0,T}=A_0\left(\frac{\omega_0}{T},\vartheta_0\right)\sin^2\vartheta_1 +A_0\left(-\frac{\omega_0}{T},\vartheta_0\right)\sin^2\vartheta_2  
+A_1\left(\frac{\omega_0}{T},\vartheta_0\right) \cos \zeta \sin\vartheta_1 \sin\vartheta_2,
\label{N0T}\\
&&\hspace{-3.5em}N_{1,T}=A_2\left(\frac{\omega_0}{T},\vartheta_0\right)\sin^2\vartheta_1 -A_2\left(-\frac{\omega_0}{T},\vartheta_0\right)
\sin^2\vartheta_2
+\sinh \frac{\omega_0}{T} \sin^2\vartheta_0\cos \zeta \sin\vartheta_1 \sin\vartheta_2,
\label{N1T}
\\
&&\hspace{-3.5em}N_{2}=2\cos\vartheta_0\sin \zeta \sin\vartheta_1 \sin\vartheta_2.\label{N2}
\end{eqnarray}
The functions $A_0\left(\omega_0/T,\vartheta_0\right)$, $A_1\left(\omega_0/T,\vartheta_0\right)$ and $A_2\left( \omega_0/T,\vartheta_0\right)$ are defined as below \cite{M0,M1,M2},
\begin{eqnarray}
&&\hspace{-3em}A_0\left(\frac{\omega_0}{T},\vartheta_0\right)=\frac{1}{2}\sin^2\vartheta_0+\exp\frac{\omega_0}{T}
\sin^4\frac{\vartheta_0}{2}+\exp\left(-\frac{\omega_0}{T}\right)\cos^4\frac{\vartheta_0}{2}, \label{A0def}\\
&&\hspace{-3em}A_1\left(\frac{\omega_0}{T},\vartheta_0\right)=\cosh \frac{\omega_0}{T}\sin^2\vartheta_0+2\left(\sin^4\frac{\vartheta_0}{2}+\cos^4\frac{\vartheta_0}{2}\right), \label{A1def}\\
&&\hspace{-3em}A_2\left(\frac{\omega_0}{T},\vartheta_0\right)=\exp\frac{\omega_0}{T}\sin^4\frac{\vartheta_0}{2}-\exp\left(-\frac{\omega_0}{T}\right)\cos^4\frac{\vartheta_0}{2}. \label{A2def}
\end{eqnarray}
The following relation holds for all the allowed values of the involved parameter \cite{GM1}:
\begin{eqnarray}
1-a_{1,T} \sin^2 \left[\upsilon_0(t)\right]+a_{2,T} \sin \left[2\upsilon_0(t)\right]=\mathfrak{A}_{0,T}+\mathfrak{A}_{1,T} \sin\left[2\upsilon_0(t)+\delta_0\right], \label{RelsqrtabsRho01tNNselect}
\end{eqnarray}
where
\begin{eqnarray}
\mathfrak{A}_{0,T}=1-\frac{a_{1,T}}{2}, \hspace{1em} \mathfrak{A}_{1,T}=\sqrt{\left(\frac{a_{1,T}}{2}\right)^2+a_{2,T}^2}. 
\label{A1A2fk}
\end{eqnarray}
The above-defined coefficients $\mathfrak{A}_{0,T}$ and $\mathfrak{A}_{1,T}$, depending on the temperature $T$ of the initial thermal state of the whole system, exhibit the following property:
\begin{eqnarray}
\hspace{-2.5em}\mathfrak{A}_{0,T}-\mathfrak{A}_{1,T}  \geqslant 0, \label{condro1nnselectgeq0}
\end{eqnarray}
for all the allowed values of the involved parameters \cite{GM1}. Thus, the right side of equation~(\ref{RelsqrtabsRho01tNNselect}) is nonnegative and the root appearing in equation~(\ref{rho01tNNselect}) is well defined for all the allowed values of the involved parameters. The angle $\delta_0$, appearing in equation~(\ref{RelsqrtabsRho01tNNselect}), belongs to the interval $\left[ 0,2\pi\right[$ and is defined via the cosine and sine functions,
\begin{eqnarray}
\cos \delta_0=\frac{a_{2,T}}{\mathfrak{A}_{1,T}}, \hspace{1em}
\sin \delta_0=\frac{a_{1,T}}{2 \mathfrak{A}_{1,T}}.\label{CosSindelta0def}
\end{eqnarray}

\subsection{Spectral densities 
}\label{22}

The SD of the system is defined in terms of the distribution of the frequency modes of the external environment and the frequency-dependent coupling function by equation~(\ref{SD}). Usually, the SD is taylored with a sufficiently smooth functions that is a power law, for frequencies that are much smaller than a cutoff frequency $\omega_c$, characterizing the frequency modes of the bath \cite{LeggettRMP1987,M1},
\begin{eqnarray}
J\left(\omega\right)= \mathfrak{c} \omega_c^{1-\alpha} \omega^{\alpha} \Lambda\left(\frac{\omega}{\omega_c}\right). \label{SD0}
\end{eqnarray}
The dimensionless constant $\mathfrak{c}$ mimics the coupling between the qubit and the bosonic environment. The SD decays as a power law, or faster, for frequencies that are much larger than the cutoff frequency $\omega_c$. The function $\Lambda\left(\omega/\omega_c\right)$, appearing in equation~(\ref{SD0}), tends to unity at low frequencies, 
\begin{eqnarray}
 \Lambda\left(\frac{\omega}{\omega_c}\right)\simeq 1, \label{Lambdazero}
\end{eqnarray}
for $0<\omega \ll \omega_c$, and vanishes at high frequencies,
\begin{eqnarray}
 \Lambda\left(\frac{\omega}{\omega_c}\right)\simeq 0, \label{Lambdainfty}
\end{eqnarray}
for $\omega \gg \omega_c$, in such a way that the following constraint is realized \cite{SDWP1,ReedSimonBook}: 
\begin{eqnarray}
\int_{0}^{+\infty} \frac{J\left(\omega\right)}{\omega}\, \rd\omega<+\infty. \label{ConstrSD0}
\end{eqnarray}
For the sake of convenience, the SD $J \left( \omega\right)$ is described via the dimensionless auxiliary function $\Omega\left(\nu\right)$, the nonegative dimensionless variable $\nu$, and the typical scale frequency $\omega_s$ of the system, 
\begin{eqnarray}
J \left(   \nu \omega_s\right)=  \omega_s\Omega\left(\nu \right), \label{JOmega}
\end{eqnarray}
for all $\nu\geqslant 0$. Similarly, the effective SD $J_T\left(\omega\right)$ is expressed in terms of the auxiliary function $\Omega_T\left(\nu\right)$, given by the form below, 
\begin{eqnarray}
\Omega_T\left(\nu\right)= \Omega\left(\nu\right)
\coth \left(\frac{\omega_s \nu}{2T}\right),
 \label{OmegaTOmega}
\end{eqnarray}
for all $\nu\geqslant 0$. For the canonical SDs described by equation~(\ref{SD0}) and the auxiliary function $\Lambda\left(\omega/\omega_c\right)$, the typical scale frequency of the system, $\omega_s$, can be identified with the cutoff frequency $\omega_c$; this property is noted by expressing form (\ref {SD0}) of the SD in terms of the scale frequency $\omega_s$ and the dimensionless variable $\nu$.

In the present scenario, the SDs under study are ohmic-like at low frequencies and exhibit a variety of high-frequency cutoffs \cite{LeggettRMP1987,BP,Weiss,GSD1,GSD2}. Additionally,  the power laws characterizing the ohmic-like SDs at low frequencies are perturbed with arbitrary powers of logarithmic forms. Positive values of the first logarithmic power enhance the power-law profile. In this way, the class of SDs under study includes and continuously departs from the ohmic-like SDs with perturbations. This condition allows to study whether and how qubit coherence is affected by perturbations of the ohmic-like regime \cite{GSD1,GSD2}. The auxiliary function $\Omega\left(\nu\right)$ defining the SDs under study is continuous for all $\nu\geqslant 0$, and vanishes as follows for $\nu\to 0^+$:
\begin{eqnarray}
&&\hspace{-0em}\Omega\left(\nu\right)\sim 
\sum_{j=0}^{\infty}
\sum_{k=0}^{m_j}c_{j,k} \nu^{\alpha_j}\left(- \ln \nu\right)^k.  \label{o0log} 
\end{eqnarray}
Expression (\ref{o0log}) provides a large variety of low-frequency behaviors including ohmic-like SDs, $m_{0}=0$, and logarithmic perturbations, $m_{0}>0$. The ohmicity parameter $\alpha_0$ is positive, $\alpha_0>0$, and the logarithmic powers $m_0, m_1, \ldots$ are finite, $0\leqslant m_j <+\infty$, for all $j=0,\ldots$. The sequence of powers $\alpha_0, \alpha_1, \ldots$, is increasing, $\alpha_{j+1}>\alpha_j$ for all $j=0,1,\ldots$, and diverges, $\alpha_j\to +\infty$, as $j\to +\infty$. The coefficients $c_{j,k}$ are chosen in such a way that the auxiliary function $\Omega\left(\nu\right)$ under study is nonnegative. Consequently, the coefficient $c_{0,m_0}$ is required to be positive, $c_{0,m_0}>0$. The coupling strength between the qubit and the bosonic environment is determined by the dimensionless constant $c_{0,m_0}$; large values of this constant, $c_{0,m_0}\gg 1$, provide the strong coupling regime, while small nonvanishing values, $0<c_{0,m_0}\ll 1$, realize the weak coupling regime. The present definition of the dimensionless coupling constant is in accordance with the one concerning the canonical form (\ref{SD0}) of the SD. For all the positive values of the ohmicity parameter $\alpha_0$, the logarithmic singularity in the origin, $\nu=0$, is removed by setting $\Omega(0)=0$. The integrability property of the SD, given by equation~(\ref{ConstrSD0}), is realized by requesting the following asymptotic condition: 
$$\Omega\left(\nu\right)= \mathcal{O}\big(\nu^{-1-\mu_0}\big),$$ as $\nu \to +\infty$, with $\mu_0>0$. Sufficiently fast decays are required for the Mellin transform $\hat{\Omega}\left(s\right)$ of the auxiliary function $\Omega\left(\nu\right)$ in the fundamental strip, as $\left|\operatorname{Im} \,s \right|\to +\infty$. Refer to \cite{GSD1,GSD2} for details. The SDs under study are assumed to be regular in such a way that the functions $\Xi_T(t)$ and $\upsilon_0(t)$, defined by equations~(\ref{XiTt}) and (\ref{upsilon0tdef}), respectively, are continuous on $\left[ 0,+\infty\right)$.

\section{Appearance of the initial postmeasurement coherence in the qubit dynamics}\label{3}

At this stage, we start our analysis. We intend to find conditions on the initial-state preparation measurement and the SD of the system such that the magnitude of the intial post-measurement coherence term of the reduced density matrix of the qubit, $\left|\rho_{0,1}\left(0\right)\right|$, appears in  the time evolution of the magnitude of the coherence term. For the sake of shortness, such an appearance 
is referred to, here, as an \emph{event}. Therefore, by definition, an event appears at any nonvanishing time instant $t'$ of the reduced dynamics of the qubit if the following condition:
\begin{eqnarray}
\left|\rho_{0,1}\left(t\right)\right| = \left|\rho_{0,1}\left(0\right)\right|,
\label{Rho01teqRho010}
\end{eqnarray}
is realized for  $t=t'>0$.

Let the external environment be initially in a thermal state at temperature $T$. Let the thermal state be decoupled from the intial state of the qubit. Then, the magnitude of the coherence term evolves as below~\cite{BP,LeggettRMP1987},
\begin{eqnarray}
&&\left|\rho_{0,1}(t)\right|=\exp \left[-\Xi_T(t)\right]\left|\rho_{0,1}(0)\right|,  \label{R01tdecoupledT}
\end{eqnarray}
for all $t\geqslant 0$, and is less than the initial magnitude,
\begin{eqnarray}
&&\left|\rho_{0,1}(t)\right|<\left|\rho_{0,1}\left(0\right)\right|,  \label{R01tdecoupledTlessR010}
\end{eqnarray}
for all $t> 0$, if the SD does not vanish on an interval of nonvanishing measure, $J\left(\omega\right)>0$, for $\omega_2\geqslant\omega\geqslant \omega_1\geqslant 0$, with $\omega_2> \omega_1$. In fact, the dephasing factor is positive in the latter condition, 
\begin{eqnarray}
&&\Xi_T(t)>0,  \label{XiTtM0}
\end{eqnarray}
for all $t > 0$.

Consider, instead, an external environment that is composed of a discrete distribution of frequency modes and is decoupled from the initial state of the qubit. Let the SD be 
\begin{eqnarray}
J\left(\omega\right)= \sum_{k=1}^{\bar{k}} \mathfrak{c}_k \delta \left(\omega-\omega_k\right),\label{SDk}
\end{eqnarray}
for all $k=1, \ldots, \bar{k} $, where $\delta \left(\omega\right)$ represents the Dirac delta function. The corresponding mode frequencies are $\omega_1, \ldots,\omega_{\bar{k}}$. Then, the initial magnitude of the coherence term evolves as below,
\begin{eqnarray}
&&\left|\rho_{0,1}(t)\right|=\exp \left[-\Xi_0(t)\right]\left|\rho_{0,1}(0)\right|,  \label{R01tdecoupled0}
\end{eqnarray}
for all $t\geqslant0$. Naturally, the dephasing factor $\Xi_0(t)$ is defined from equation~(\ref{XiTt}) by substituting the effective SD $J_T\left(\omega\right)$ with the SD $J\left(\omega\right)$. Due to the discrete distribution of frequency modes, the magnitude of the initial postmeasurement coherence term appears in its time evolution, 
\begin{eqnarray}
&&\left|\rho_{0,1}\left(\frac{2\piup n_j}{\omega_j}
\right)\right|=\left|\rho_{0,1}(0)\right|, \label{Rho01tRho010discrete}
\end{eqnarray}
at any time instant $\left(2\piup n_j/\omega_j\right)$, such that $n_j \in \mathbb{N}=\left\{1,2,\ldots\right\}$, and the ratio  $\left(\omega_j/ \omega_{j'} \right)$ is a positive rational number, $\left(\omega_j/ \omega_{j'}\right) \in \mathbb{Q}^+$, for all $j,j'=1,\ldots,\bar{k} $, such that $j\neq j'$. The set $ \mathbb{Q}^+$ represents the set of positive rational numbers. Particularly, the initial magnitude of the coherence term of the qubit appears at any time instant $\left(2\piup n_1/\omega_1\right)$, with $n_1 \in \mathbb{N}$, in the special case where the external environment is represented by one single oscillator, $\bar{k}=1$,

Let the initial state of the qubit be prepared via a nonselective measurement scheme \cite{M0}. Then, the magnitude of the initial coherence term, $\left|\rho_{0,1}(0)\right|$, appears at any nonvanishing time instant $t'$ that is solution of the following equation:
\begin{eqnarray}
\sqrt{1-a_{1,T} \sin^2 \left[\upsilon_0\left(t\right)\right]+a_{2,T} \sin \left[2\upsilon_0\left(t\right)\right]}=\exp\left[\Xi_T\left(t\right)\right], \label{tpsm}
\end{eqnarray}
for $t=t'>0$. The existence of positive solutions of equation~(\ref{tpsm}) is analyzed below by expressing this equation in the following form:
\begin{eqnarray}
f(t)=g(t), \label{tpnsmfg}
\end{eqnarray}
where
\begin{eqnarray}
&& f\left(t\right)=\sqrt{1-a_{1,T} \sin^2 \left[\upsilon_0\left(t\right)\right]+a_{2,T} \sin \left[2\upsilon_0\left(t\right)\right]},  \label{fdef}\\
&& g\left(t\right)=\exp\left[\Xi_T\left(t\right)\right], \label{gdef}
\end{eqnarray}
 for all $t \geqslant 0$, and studying the behaviors of the involved functions $f(t)$ and $g(t)$. The argument of the square root defining the function $f(t)$, equation~(\ref{fdef}), is nonnegative \cite{GM1,GM2}. Thus, the function $f(t)$ is properly defined on $\left[0,+\infty\right)$. The nonnegative functions $f\left(t\right)$ and $g\left(t\right)$ are continuous on $\left[0,+\infty\right)$ as the functions $\Xi_T(t)$ and $\upsilon_0(t)$ are continuous on the same set of nonnegative real numbers. The functions $f(t)$ and $g(t)$ exhibit, at $t=0$, and $t=+\infty$, the following behaviors:
\begin{eqnarray}
&& f\left(0\right)=g\left(0\right)=1,  \label{f0g0}\\
&& f'\left(0^+\right)=a_{2,T}\int_{0}^{+\infty}\frac{J\left(\omega\right)}{\omega} \,\rd\omega>g'\left(0^+\right)=0, \label{fpgp0}\\&&
f\left(+\infty\right)<g\left(+\infty\right),  \label{fginfty}
\end{eqnarray}
for $a_{2,T}>0$. The latter condition is equivalent to the following one:
\begin{eqnarray}
&& N_{2}>0, \label{N2M0}
\end{eqnarray}
as $N_{0,T}\geqslant 0$, for all allowed values of the involved parameters \cite{GM1,GM2}. Particularly, relation (\ref{fginfty}) is obtained from the asymptotic behaviors of the auxiliary function $\upsilon_0(t)$ and the dephasing factor $\Xi_T(t)$, for $t\to +\infty$, that are described in the Appendix, for the sake of clarity. Thus, functions $f\left(t\right)$ and $g\left(t\right)$ are continuous on $\left[\right. 0,+\infty \left. \right)$ and fulfill relations (\ref{f0g0})--(\ref{fginfty}). Consequently, equation~(\ref{tpnsmfg}) exhibits one positive solution, at least, if the required conditions hold. Thus, the following basal property holds for the time evolution of the coherence term of the qubit: there is one nonvanishing time instant, $t=t'_1>0$, at least, solving equation~(\ref{tpsm}), if condition (\ref{N2M0}) holds. The parameter $N_2$ and, consequently, condition~(\ref{N2M0}), are determined uniquely by the initial-state preparation measurement. Hence, it is convenient to introduce the class $\mathfrak{M}$ of nonselecting preparation measurements fulfilling condition (\ref{N2M0}); these measurement schemes are characterized by the following values of the polar angles $\vartheta_0$, $\vartheta_1$, $\vartheta_2$, and the difference $\zeta$ of the azimuth angles $\zeta_1$ and $\zeta_2$:
\begin{eqnarray}
&&\hspace{-1em}
\vartheta_0 \in \left[ 0,\pi/2 \right),\hspace{0.5em}
\vartheta_1,\vartheta_2\neq 0,\piup,
\hspace{0.5em}
\zeta\in \left(-2\piup, -\piup \right)  \cup \left(0, \piup \right), \label{N2g01}\\
&&\hspace{-1em}
\vartheta_0 \in \left( \pi/2 , \pi \right],\hspace{0.5em}
\vartheta_1,\vartheta_2\neq 0,\piup,
\hspace{0.5em}
\zeta \in \left(-\piup, 0 \right)  \cup \left(\piup, 2\piup \right).\label{N2g02}
\end{eqnarray}

In summary, let the initial-state of the qubit be prepared with any of the nonselective measurement schemes that belong to the class $\mathfrak{M}$. Then, one event appears, at least, in the qubit dynamics of the purely dephasing model under study at 
any temperature of the thermal bath. The present property holds if the coupling between the qubit and the thermal bath is characterized by regular SDs that are ohmic-like at low frequencies, possibly perturbed by logarithmic laws, with a variety of high-frequency cutoffs, Section \ref{22}. Relevantly, the event appears regardless of the strength of the coupling between the qubit and the thermal bath, being arbitrarily weak or strong. In fact, condition (\ref{N2M0}), realizing the event, holds for any positive value of the dimensionless coupling constant $c_{0,m_0}$, defining the SDs under study at low frequency, being arbitrarily small or large. Note that the nonselective preparation measurements of the class $\mathfrak{M}$ play a relevant role in qubit coherence; in fact, these measurement schemes induce a short-time increase of the magnitude of the initial postmeasurement coherence term \cite{GM0}. The increasing rate is enhanced (diminished) if the coupling strength is magnified (reduced). However, the short-time increasing behavior of coherence is realized uniquely by condition (\ref{N2M0}), regardless of the nature, strong or weak, of the coupling between qubit and thermal bath.

\section{Event with maximal post-measurement coherence}\label{4}

In the present section, we investigate whether and how the realization of an event might be used to maintain coherence in the qubit dynamics. The maximal magnitude of the initial post-measurement coherence term is realized by determined initial-state preparation measurements \cite{GM0}; in this case, an event would propose the maximal magnitude of coherence at the corresponding time instant of the qubit dynamics. The present property might be relevant for the protection of qubit coherence in quantum information processing.

The magnitude of the initial post-measurement coherence term exhibits the following upper bound~\cite{GM2}:
\begin{eqnarray}
\left|\rho_{0,1}(0)\right|\leqslant\frac{1}{2}. \label{rho0half}
\end{eqnarray}
Therefore, preparing the maximal amount of the initial postmeasurement coherence and inducing the appearance of an event at the nonvanishing time instant $t'$ would realize the following condition:
\begin{eqnarray}
\left|\rho_{0,1}\left(t\right)\right| = \left|\rho_{0,1}\left(0\right)\right|=\frac{1}{2},
\label{Rho01teqRho010Max}
\end{eqnarray}
for  $t=t'>0$. The upper bound, $1/2$, is provided at any nonvanishing temperature by the class $\mathfrak{G}$ of nonselective measurement schemes that are described by the following values of the involved polar angles and difference of the azimuthal angles $\zeta_1$ and $\zeta_2$:
\begin{eqnarray}
\hspace{-2em} 
\vartheta_1=\vartheta_2 =\frac{\piup}{2}, \hspace{1em} \zeta=0, \hspace{1em}\forall \,\, \vartheta_0\in 
\left[0,\piup\right]. \label{SNMSRho12}
\end{eqnarray}
Unfortunately, the nonselective measurement schemes realizing maximal post-measurement coherence, class $\mathfrak{G}$, are characterized by vanishing value of the angle $\zeta$. Therefore, the measurement schemes belonging to the class $\mathfrak{G}$ do not fulfill condition (\ref{N2M0}), and, thus, do not belong to the class $\mathfrak{M}$ of nonselective preparation measurements. Hence, the above-reported measurement schemes providing maximal magnitude of the initial post-measurement coherence do not meet the condition that is sufficient for the realization of one event, at least, for the class of SDs introduced in section \ref{22}.

The magnitude of the initial post-measurement coherence, equation~(\ref{rho01t0NNselect}), is properly approximated by the expression below \cite{GM2},
\begin{eqnarray}
&&\hspace{-0.4em}\left|\rho_{0,1}(0)\right|\simeq \frac{1}{2}
\sqrt{\sin^4 \frac{\vartheta_0}{2}\sin^2 \vartheta_1+\cos^4 \frac{\vartheta_0}{2}\sin^2 \vartheta_2+\frac{1}{2}\sin^2 \vartheta_0
\sin \vartheta_1\sin \vartheta_2 \cos \zeta
}, \nonumber \\ &&\hspace{-1em}\label{rho010T0}
\end{eqnarray}
at low temperature, $0<T\ll \omega_0$. Form (\ref{rho010T0}) realizes the upper bound, $1/2$, in the limit of vanishing temperature compared to the transition frequency of the qubit, $\left(T/\omega_0\right) \to 0^+$, for the following values of the involved angles:
\begin{eqnarray}
&&\hspace{-2em} 
\vartheta_0 = 0, \hspace{1em}\vartheta_2 =\frac{\piup}{2},
\hspace{1em}\forall \,\, \vartheta_1\in 
\left[0,\piup\right], \hspace{1em}\forall \,\, \zeta\in 
\left(-2\piup,2\piup \right) , \label{F1}
\\
&&\hspace{-2em} 
\vartheta_0 = \piup, \hspace{1em}\vartheta_1 =\frac{\piup}{2},
\hspace{1em}\forall \,\, \vartheta_2\in 
\left[0,\piup\right], \hspace{1em}\forall \,\, \zeta \in 
\left(-2\piup,2\piup\right).  \label{F2}
\end{eqnarray}
The class $\mathfrak{F}$ of nonselective preparation measurements is defined by relations (\ref{F1}) and (\ref{F2}), for the sake of clarity. Thus, by definition, the maximum magnitude of the initial postmeasurement coherence is approached at low temperature, $0<T\ll \omega_0$, by adopting any nonselective preparation measurement that belongs to the class $\mathfrak{F}$.

Let the class $\mathfrak{K}$ be composed of the nonselective preparation measurements that belong both to the class $\mathfrak{M}$ and the class $\mathfrak{F}$,
\begin{equation}\mathfrak{K}=\mathfrak{M} \cap\mathfrak{F}.
\label{K}
\end{equation}
By definition, the nonselective preparation measurements of the nonempty class $\mathfrak{K}$ are characterized by the following values of the involved angles:
\begin{eqnarray}
&&\hspace{-2em} 
\vartheta_0 = 0, \hspace{1em}\vartheta_2 =\frac{\piup}{2},
\hspace{1em}\forall \,\, \vartheta_1\in 
\left(0,\piup\right), \hspace{1em}\forall \,\, \zeta\in 
\left(-2\piup,-\piup\right) \cup \left(0,\piup\right), \label{K1}
\\
&&\hspace{-2em} 
\vartheta_0 = \piup, \hspace{1em}\vartheta_1 =\frac{\piup}{2},
\hspace{1em}\forall \,\, \vartheta_2\in 
\left(0,\piup\right), \hspace{1em}\forall \,\, \zeta\in 
\left(-\piup,0\right) \cup \left(\piup,2\piup\right). \label{K2}
\end{eqnarray}
Thus, the nonselective preparation measurements belonging to the class $\mathfrak{K}$ induce the appearance of one event, at least, in the qubit dynamics and the magnitude of the coherence term approaches the maximum value, $1/2$,  at the time instant of the event, if the temperature of the thermal bath is much lower than the transition frequency of the qubit, $0<T \ll \omega_0$. Therefore, condition (\ref{Rho01teqRho010Max}) is realized, approximately, at small temperature, by the event if the above-reported preparation measurements are adopted.

\section{Event in ohmic coupling regime }\label{5}

In the present section, we investigate the appearance of events in the qubit dynamics and, possibly, evaluate the corresponding time instants in the case where the SD is ohmic at low frequencies and exhibits a high-frequency exponential cutoff. The spectral density 
under study, $J_1\left(\omega\right)$, is described via equation~(\ref{JOmega}) by the auxiliary function $\Omega_{1}\left(\nu\right)$, given by the following form:
\begin{eqnarray}
\Omega_{1}\left(\nu\right)= \nu\exp\left(-\lambda \nu\right)
\label{Omega1}
\end{eqnarray}
for all $\nu \geqslant 0$, with $\lambda >0$. The coupling constant of the spectral density $J_1\left(\omega\right)$ is equal to unity.

The auxiliary function $\upsilon_0(t)$, corresponding to the SD $J_1\left(\omega\right)$, is given by the following expression:
\begin{eqnarray}
\upsilon_{0,1}(t)= \arctan \frac{\tau}{\lambda}, \label{upsilon01}
\end{eqnarray}
for all $t \geqslant 0$, where $\tau=\omega_s t$. The dephasing factor corresponding to the SD $J_1\left(\omega\right)$ is evaluated from equation~(\ref{XiTt}), approximately, by neglecting the contribution of the term $\coth\left(\omega/2 T\right)$ that appears in equation~(\ref{SDT}). In this way, the dephasing factor is approximated by the following analytical form:
\begin{eqnarray}
&&\hspace{-2.0em}\Xi_{0,1}(t)=
\ln \sqrt{1+\left( \frac{\tau}{\lambda}\right)^2}.
\label{Xi01}
\end{eqnarray}
The above-performed approximation refers to the condition where the external environment is a reservoir of frequency modes, $T=0$.  Thus, form (\ref{Xi01}) is adopted, here, as an approximation of the dephasing factor that is used at low temperature, $0<T \ll \omega_0$. A detailed analytical description of the dephasing factor is provided in reference~\cite{M1},  both in vacuum and for a thermal bath at an arbitrary nonvanishing temperature, by considering ohmic-like SDs with an arbitrarily positive ohmicity parameter and an high-frequency exponential cutoff.

The appearence of one or more events in the present ohmic coupling regime, described by the spectral density $J_1\left(\omega\right)$, 
is equivalent to the existence of one or more positive solutions of the following cubic equation of the nonnegative real variable $\tau$,
\begin{eqnarray}
\tau^3+C_{1,0^+} \tau+C_{0,0^+}=0. \label{cubicEq}
\end{eqnarray}
 The cubic equation (\ref{cubicEq}) is obtained from equation~(\ref{tpsm}) by adopting form (\ref{upsilon01}) for the auxiliary function $\upsilon_{0}(t)$, and the approximated form (\ref{Xi01}) for the dephasing factor $\Xi_{T}(t)$, for all $t \geqslant 0$. Constants $C_{0,0^+}$ and $C_{1,0^+} $ are obtained from the forms below,
\begin{eqnarray}
&&C_{0,T}=-2\lambda^3 \frac{N_2}{N_{0,T}},\label{C0T} \\
&&C_{1,T}=\lambda^2\left(2-\frac{N_{1,T}^2+N_2^2}{N_{0,T}^2}\right),\label{C1T} 
\end{eqnarray}
in the low-temperature limit, $0<T\ll   \omega_0$. The following relations characterize the magnitudes of the constants $C_{0,0^+}$ and $C_{1,0^+} $,
\begin{eqnarray}
&&\left|C_{0,0^+}\right| \ll 1,\label{C00}  \\
&&C_{1,0^+}\simeq \lambda^2>0. \label{C10} 
\end{eqnarray}
The sign of the coefficient $C_{0,0^+}$ is crucial for the appearance of one event in the reduced dynamics of the qubit. In fact, the number of positive solutions of equation~(\ref{cubicEq}) is related to the changes of sign of the coefficients of the powers of the variable $\tau$, that are listed in descending order. As a matter of fact, one event appears, at most, in the reduced dynamics of the qubit, as one change of sign is allowed, at most, by the involved coefficients. The change of sign is provided by the following condition: 
\begin{eqnarray}
&& C_{0,0^+}<0. \label{C00l0}
\end{eqnarray}
The latter condition identifies nonselective preparation measurements such that 
\begin{eqnarray}
&& \frac{N_2}{N_{0, T}}>0, \label{1eventT0cond}
\end{eqnarray}
for $0<T\ll   \omega_0$. Condition (\ref{1eventT0cond}) is equivalent to condition (\ref{N2M0}) as $N_{0,T}\geqslant 0$, for all $T>0$, and, consequently, $N_{0,0^+}\geqslant 0$, for all allowed values of the involved parameters \cite{GM2}. No event appears in the time evolution of the magnitude of the coherence term, $\left|\rho_{0,1}\left(t\right)\right|$, if 
\begin{eqnarray}
&& N_2\leqslant 0.\label{0eventT0cond}
\end{eqnarray}
In fact, no change of sign occurs in the ordered coefficients of the cubic equation (\ref{cubicEq}) if
\begin{eqnarray}
&& C_{0,0^+}\geqslant 0. \label{C00geq0}
\end{eqnarray}
Let condition (\ref{C00l0}) hold. Then, there exists one positive solution, $\tau_1>0$,  of the cubic equation (\ref{cubicEq}),
\begin{eqnarray}
&&\hspace{-2em}\tau_1=\frac{2^{-1/3}}{\sqrt{3}}\left[
\left(
\sqrt{27 C_{0,0^+}^2+ 4 C_{1,0^+}^3}
 -3^{3/2}C_{0,0^+}
\right)^{1/3}-\left(\sqrt{27 C_{0,0^+}^2+ 4 C_{1,0^+}^3}+3^{3/2}C_{0,0^+}
\right)^{1/3}
\right],  
\label{tau1ohmic}
\end{eqnarray}
providing the time instant $t_1$ of the event,
\begin{eqnarray}
t_1=\frac{ \tau_1}{\omega_s}. \label{t1ohmic}
\end{eqnarray}
The time instant $t_1$ is properly approximated by the following simplified form at low temperature:
\begin{eqnarray}
&&\hspace{-2em}t_1\simeq \frac{ \lambda  }{\omega_s}
\Upsilon\left(\theta_0,\theta_1,\theta_2,\zeta\right)\exp \left(-\frac{\omega_0}{T}\right),
\label{t1approx}
\end{eqnarray}
for $0<T\ll \omega_0$, such that 
\begin{eqnarray}
\exp \left(-\frac{\omega_0}{T}\right)\ll1.
\label{expo0Tmm1}
\end{eqnarray}
 The term $\Upsilon\left(\theta_0,\theta_1,\theta_2,\zeta\right)$ is determined uniquely by the initial-state nonselective preparation measurement,
\begin{eqnarray}
&&\hspace{-2em}\Upsilon\left(\theta_0,\theta_1,\theta_2,\zeta\right)=
\frac{8\cos \theta_0 \sin \theta_1\sin \theta_2 \sin \zeta}{
2\left[\cos^4 \left(\theta_0/2\right)\sin^2 \theta_2+   \sin^4 \left(\theta_0/2\right)\sin^2 \theta_1\right]+ 
\sin^2 \theta_0  \sin \theta_1\sin \theta_2  \cos \zeta }, 
\label{Upsilon}
\end{eqnarray}
for all allowed values of the involved parameters. The term $\Upsilon\left(\theta_0,\theta_1,\theta_2,\zeta\right)$ can be expressed via form~(\ref{rho010T0}), the expression for  the magnitude of the initial post-measurement coherence at low temperature, $0<T\ll \omega_0$, 
\begin{eqnarray}
&&\hspace{-2em}\Upsilon\left(\theta_0,\theta_1,\theta_2,\zeta\right) \simeq 
\frac{N_2}{
2  \left|\rho_{0,1}(0)\right|^2}, \label{Upsilon2}
\end{eqnarray}
for all allowed values of the involved parameters.

Let the initial state of the qubit be prepared with any measurement scheme of the class $\mathfrak{K}$. Then, the magnitude of the coherence term approaches the maximum value, $1/2$, at low temperature, $0<T\ll \omega_0$, at the 
time instant $t_1$, estimated via form (\ref{t1approx}), with 
\begin{eqnarray}
&&\hspace{-2em}\Upsilon\left(0,\theta_1,\frac{\piup}{2},\zeta\right)=4 \sin \vartheta_1 \sin \zeta, 
\label{Upsilon11}
\end{eqnarray}
if any of the nonselective preparation measurements (\ref{K1}) are chosen, and 
\begin{eqnarray}
&&\hspace{-2em}\Upsilon\left(\piup,\frac{\piup}{2},\theta_2,\zeta\right)=-4 \sin \vartheta_2 \sin \zeta, 
\label{Upsilon12}
\end{eqnarray}
if any of the nonselective preparation measurements (\ref{K2}) are adopted. The maximal value of the appro\-xi\-ma\-ted time instant $t_1$, over the schemes of the class $\mathfrak{K}$, is the time instant $t_{1,M}$, given by the expression below,
\begin{eqnarray}
&&\hspace{-2em}t_{1,M}\simeq \frac{4 \lambda  }{\omega_s} \exp \left(-\frac{\omega_0}{T}\right).
\label{t1approxMax}
\end{eqnarray}
The time instant $t_{1,M}$ is obtained via the schemes of the class $\mathfrak{K}'$, subclass of the class 
$\mathfrak{K}$, that are defined by the following values of the involved angles:
\begin{eqnarray}
&&\hspace{-2em} 
\vartheta_0 = 0, \hspace{1em}\vartheta_1=\vartheta_2 =\frac{\piup}{2},
\hspace{1em} \zeta=-\frac{3\piup}{2}=\frac{\piup}{2}, \label{K1max}
\\
&&\hspace{-2em} 
\vartheta_0 = \piup, \hspace{1em}\vartheta_1=\vartheta_2 =\frac{\piup}{2},
\hspace{1em} \zeta=-\frac{\piup}{2}=\frac{3\piup}{2}.\label{K2max}
\end{eqnarray}

The present investigation aims to use the event as a way to dispose of the maximal magnitude of the initial post-measurement coherence in the time evolution of the coherence term at an arbitrarily chosen time instant of the typical time scale of the system. Unfortunately, the time instant $t_{1,M}$, given by equation~(\ref{t1approxMax}), is still too short compared to the typical time scale of the system, $t_{1,M} \ll 1/\omega_s$, as condition (\ref{expo0Tmm1}) holds at low temperature, $0<T\ll \omega_0$. Qualitatively, at low temperature, the time instant of the event tends to vanish and the event overlaps with the initial post-measurement coherence, in the present ohmic coupling regime, if the cutoff frequency has the same order of magnitude as the scale frequency, $\lambda \simeq 1$. Moreover, the magnitude of the initial post-measurement coherence term largely increases at short times for special nonselective preparation measurements \cite{M0,M1,M2,M3,M4,GM0}. Thus, the latter strategy is certainly more fruitful than the former, to dispose of quantum coherence in the time evolution of a qubit. However, the former approach might be effective in the case where the event appears at intermediate times of the typical time scale of the system, $1/\omega_s$, instead of short times. In this way, the initial post-measurement coherence, possibly maximal, would be available at intermediate times of the qubit dynamics.

Let the purely ohimc SD  $J_1\left(\omega\right)$ be engineered in such a way that the parameter $\lambda$, defining the cutoff frequency $\left(\omega_s/\lambda\right)$, fulfills the following condition:
\begin{eqnarray}
&&\hspace{-2em} 4 \lambda\exp \left(-\frac{\omega_0}{T}\right) \simeq \mathfrak{T},
\label{lomTsimeq1}
\end{eqnarray}
for intermediate values of the dimesionless quantity $\mathfrak{T}$. Condition (\ref{lomTsimeq1}) is realized at low temperature, $0<T\ll \omega_0$, by  sufficiently large values of the parameter $\lambda$, or, equivalently, by sufficiently small values of the cutoff frequency $\left(\omega_s/\lambda\right)$. In this way, the maximal time instant  $t_{1,M}$ of the single event reaches the typical time scale of the system, 
\begin{eqnarray}
&&\hspace{-2em}t_{1,M}\simeq \frac{\mathfrak{T} }{\omega_s}.
\label{t1scaletime}
\end{eqnarray}

In summary, a single event appears, approximately, at the time instant $\left(\mathfrak{T} /\omega_s\right)$ of the typical time scale of the system, $1/\omega_s$, at low temperature, $0<T\ll \omega_0$, by using any of the initial state preparation measurements that belong to the class $\mathfrak{K}'$, if the ohmic SD $J_1\left(\omega\right)$ is engineered in such a way that the cutoff frequency $\left(\omega_s/\lambda\right)$ realizes condition (\ref{lomTsimeq1}). Qualitatively, the decrease of the cutoff frequency favors the coupling of the qubit with the low-frequency modes and reduces the effects of the coupling with the high-frequency modes; this condition results in an increase of the maximal time instant of the single event under study.

\section{Summary and conclusions}\label{6}

In the last decades, great deal of attention has been devoted to maintaining and enhancing coherence of a qubit in order to protect the related information from the detrimental effects of the external environment~\cite{DV1995,MPZ2000}. Many studies have been performed on decoherence processes of a qubit that interacts with a thermal bath according to a purely dephasing model~\cite{BP,Weiss,LeggettRMP1987,RH1,U1995}. The initial-state nonselective preparation measurement and the SD of the system determine the short-time increasing or decreasing behaviors of coherence and the appearance of decoherence-recoherence processes in the purely dephasing model~\cite{BP,measure,measure2,measure3,measure4,measure5,M0,M1,M2,M3,M4,DRZ,LV15,DGL13,GM0,GM1,GM2,GSD1,GSD2}.

In the present research work, we have considered a purely dephasing model and investigated the appearance of the initial amount of coherence in the time evolution of the reduced density matrix of the qubit. Such an appearance is referred to, here, as an event. We have determined the class $\mathfrak{M}$ of the initial-state nonselective preparation measurements that provide one event, at least, in the time evolution of the coherence term for any temperature of the thermal bath, and the ohmic-like SDs under study with possible perturbations. The magnitude of the initial post-measurement coherence term approaches the maximal value if the temperature of the thermal bath is much smaller than the transition frequency of the qubit and the nonselective preparation measurement belongs to the determined class $\mathfrak{F}$; these peculiarities allow to identify the nonempty class $\mathfrak{M} \cap \mathfrak{F}$ of nonselective preparation measurements that provide one event, at least, such that the magnitude of the coherence term approaches the maximal value at low temperature.

 We have continued our investigation attempting to determine the number of events and evaluate the corresponding time instants under more specific conditions. As a matter of fact, we have considered a coupling regime that is described by a purely ohmic SD with a high-frequency exponential cutoff. At low temperature, the time evolution of the coherence term exhibits one single event, at most, that appears uniquely if the nonselective preparation measurement belongs to the class $\mathfrak{M}$; this property is in accordance with the analysis of the events that is performed under the above-described general conditions. At low temperature, coherence approaches the maximal value in the event and the corresponding time instant is maximized if special initial state preparation measurements are chosen from the class $\mathfrak{M} \cap \mathfrak{F}$. Unfortunately, the maximal time instant of the single event is still short compared to the typical time scale of the system, and the initial post-measurement coherence is produced by the event uniquely at short times. The present issue is solved by properly reducing the cutoff frequency of the SD.

In conclusion, in a purely dephasing model, the maximal magnitude, $1/2$, of the initial post-measurement coherence term is approached, approximately, at an arbitrary time instant of the typical time scale of the system if the following conditions are realized: low temperature of the thermal bath compared to the transition frequency of the qubit; engineering purely ohmic SD with exponential high-frequency cutoff and sufficiently small cutoff frequency; choosing special nonselective preparation measurements that maximize, approximately, the initial post-measurement coherence at low temperature, provide the event and maximize the corresponding time instant.

\appendix
\counterwithin{figure}{section}
\counterwithin{table}{section}

\section*{Appendix}
\setcounter{figure}{0}
\setcounter{section}{1}

Let the external environment be represented by a discrete distribution of frequency modes. The SD $J\left(\omega\right)$ is a sum of Dirac delta functions that are centered in the corresponding mode frequencies, equation~(\ref{SDk}). An event appears at any time instant $t'$ such that the dephasing factor vanishes,
\begin{eqnarray}
&&\Xi_0 \left(t\right)=0,\label{Xiteq0}
\end{eqnarray}
for $t=t'>0$. The latter relation holds if the term $\cos \left(\omega_j t'\right)$ equals unity for all $j=1, \ldots, \bar{k}$. Consequently, the following solution is found:
\begin{eqnarray}
&&t'=\frac{2\piup n_j}{\omega_j},\label{tpdiscrete}
\end{eqnarray}
 with $n_j \in \mathbb{N}$, on condition that 
\begin{eqnarray}
&&\frac{ n_j}{\omega_j}=\frac{ n_{j'}}{\omega_{j'}},\label{njojrational}
\end{eqnarray}
 for all $j,j'=1,\ldots,\bar{k} $, such that $j\neq j'$. The latter condition means that the ratio  $\omega_j/ \omega_{j'} $ is a positive rational for all $j,j'=1,\ldots,\bar{k} $, such that $j\neq j'$. In this way, relation (\ref{Rho01tRho010discrete}) is proved.

Let the initial state of the qubit be prepared with a nonselective measurement scheme. Relation (\ref{tpsm}) is obtained by applying condition (\ref {Rho01teqRho010}) to equation~(\ref{rho01tNNselect}). The argument of the square root appearing in the left side of equation~(\ref{tpsm}) is positive for all allowed values of the involved parameters due to relations~(\ref{RelsqrtabsRho01tNNselect})--(\ref{CosSindelta0def}). Conditions (\ref{f0g0}) and (\ref{fpgp0}) are obtained in straightforward manner from equations~(\ref{upsilon0tdef}), (\ref{XiTt}), (\ref{fdef}), and (\ref{gdef}). Relation (\ref{fginfty}) is derived from the long-time behaviors of the functions $f\left(t\right)$ and $g\left(t\right)$, defined by  equations~(\ref{fdef}) and (\ref{gdef}), respectively. The required asymptotic analysis is determined by the long-time behaviors of the functions $\Xi_T\left(t\right)$ and $\upsilon_0\left(t\right)$ \cite{GSD1,GSD2,GM1,M1}.

Consider the class of SDs that are introduced in section \ref{22}. Over long times, $t \gg 1/\omega_s$, the dephasing factor $\Xi_T(t)$ diverges as a product of a power law and a power of logarithmic law if $0< \alpha_0<2$, $\alpha_0\neq1$, and $m_0>0$; diverges as a power law if $0< \alpha_0<2$, $\alpha_0\neq1$, and $m_0=0$; diverges as product of a linear law and a power of logarithmic law if $ \alpha_0=1$, and $m_0>0$; diverges linearly if $\alpha_0=1$, and $m_0=0$; diverges as a power of logarithmic law if $ \alpha_0= 2$ and $m_0 \geqslant 0$; converges to the following asymptotic value:
\begin{eqnarray}
\hspace{-0.9em}\Xi_T\left(+\infty\right)=\int_0^{\infty}\frac{ J_T\left(\omega\right)}{\omega^2}\,
\rd \omega,
 \label{Xi003T}
\end{eqnarray}
 for $\alpha_0 >2$, and $m_0 \geqslant 0$.

Consider, again, the class of SDs that are introduced in section \ref{22}. Over long times, $t \gg 1/\omega_s$, the auxiliary function $\upsilon_0\left(t\right)$ diverges as product of a power law and a power of logarithmic law for $0< \alpha_0<1$, and $m_0>0$; diverges as a power law for $0< \alpha_0<1$, and $m_0=0$; diverges as a power of logarithmic law for $ \alpha_0=1$, and $m_0>0$; converges to the following asymptotic value:
\begin{eqnarray}
\upsilon_0\left(+\infty\right) =\frac{\piup c_{0,0}}{2}, \label{v0tInf3}
\end{eqnarray}
 for $\alpha=1$, and $m_0=0$; tends to vanish for $ \alpha_0>1$, and $m_0\geqslant 0$.

The above-reported asymptotic behaviors of the dephasing factor $\Xi_T(t)$ and the auxiliary function $\upsilon_0(t)$ allow to evaluate in straightforward manner and compare the asymptotic behaviors of the functions $f(t)$ and $g(t)$ for the same values of the ohmicity parameter $\alpha_0$ and the logarithmic power $m_0$ characterizing the SDs under study. Relation  (\ref{fginfty}) holds for the whole class of SDs introduced in section~\ref{22}. We conclude that conditions (\ref{f0g0})--(\ref{fginfty}) are realized at any nonvanishing temperature, $T>0$, of the thermal bath by any of the SDs introduced in Section \ref{22}. Conditions (\ref{f0g0})--(\ref{fginfty}) are sufficient for the existence of one positive solution, at least, of equation~(\ref{tpsm}), or, equivalently, (\ref{tpnsmfg}), as the functions $f(t)$ and $g(t)$ are continuous on $\left[ 0,+\infty \right)$. 

Condition (\ref{N2M0}) is obtained from the definition of the parameter $a_{2,T}$, by observing that the following relation: $N_{0,T}\geqslant 0$, holds for all allowed values of the involved parameters and at any temperature~\cite{GM1}. Additionally, condition (\ref{N2M0}) provides the class $\mathfrak{M}$ of measurement schemes that are defined by relations~(\ref{N2g01}) and (\ref{N2g02}).

The choice of the SD $J_1\left(\omega\right)$, defined via equation~(\ref{Omega1}), provides form (\ref{upsilon01}) of the auxiliary function $\upsilon_0\left(t\right)$, and form (\ref{Xi01}) of the dephasing factor for $T\gtrsim 0$, and all $t \geqslant 0$. Consider equation~(\ref{tpsm}) and adopt form (\ref{upsilon01}) for the auxiliary function $\upsilon_{0}(t)$, and the approximated form (\ref{Xi01}) for the dephasing factor $\Xi_{T}(t)$ at small temperature, $0<T\ll\omega_0$, for all $t \geqslant 0$. In this way, equation~(\ref{tpsm}) is approximated by the following equation:
\begin{eqnarray}
\sqrt{1-a_{1,T}\frac{\xi^2}{1+\xi^2}+ 2 a_{2,T}\frac{\xi}{1+\xi^2}}=
\sqrt{1+\xi^2}, \label{tpapprox1}
\end{eqnarray}
where $\xi=\tau/\lambda\geqslant 0$, for all $\tau \geqslant 0$, with $\lambda>0$. The arguments of the square roots appearing in the left and right side of the above-reported equation are positive for all allowed values of the involved parameters and $\xi \geqslant 0$. Thus, straightforward algebra shows that equation~(\ref{tpapprox1}) is equivalent to the following crucial equation:
\begin{eqnarray}
\xi\left(
\xi^3+ \lambda^{-2}C_{1,T} \xi+ \lambda^{-3}C_{0,T}\right) =0, \label{xitpsm}
\end{eqnarray}
for all allowed values of the involved parameters and $\xi \geqslant 0$. The coefficients $C_{0,T}$ and $C_{1,T}$ are given by equations~(\ref{C0T}) and (\ref{C1T}), respectively. The vanishing solution, $\xi=\tau=t=0$, does not provide an event and is, therefore, discarded. The resulting cubic equation provides equation~(\ref{cubicEq}) and relations (\ref{C00}) and~(\ref{C10}) by performing the low-temperature limit, $0<T\ll \omega_0$, via relation (\ref{expo0Tmm1}). 

The discriminant of the cubic equation (\ref{cubicEq}) is positive,
\begin{eqnarray}
&&27 C_{0,0^+}^2+ 4 C_{1,0^+}^3>0, 
\label{discriminantohmic1}
\end{eqnarray}
if condition (\ref{C00l0}) holds. Thus, the cubic equation (\ref{cubicEq}) exhibits one real-valued solution, and two complex conjugate  solutions \cite{AbStHandbook}. The real-valued solution is positive, $\tau_1>0$, as the coefficients of the powers of the variable $\tau$, listed in descending order in equation (5.4), exhibit one change of sign.\. Equivalently, expression (\ref{tau1ohmic}) is positive for all allowed values of the involved parameters,
\begin{eqnarray}
\Big(\sqrt{27 C_{0,0^+}^2+ 4 C_{1,0^+}^3}-3^{3/2}C_{0,0^+}\Big)^{1/3}>
\Big(\sqrt{27 C_{0,0^+}^2+ 4 C_{1,0^+}^3}+3^{3/2}C_{0,0^+}\Big)^{1/3},
\label{tau1ohmicM0}
\end{eqnarray}
if condition (\ref{C00l0}) holds. The approximated form (\ref{t1approx}) of the time instant $t_1$ and the term $\Upsilon\left(\theta_0,\theta_1,\theta_2,\zeta\right)$, given by equation~(\ref{Upsilon}), are obtained by evaluating the asymptotic expansion of form (\ref{tau1ohmic}) 
for small values of the term $\exp \left(-\omega_0/T\right)$, as relation (\ref{expo0Tmm1}) holds in the low-temperature limit under study. Form~(\ref{Upsilon2}) is obtained from equations~(\ref{rho010T0}) and (\ref{Upsilon}) in straightforward manner. The values of the polar and azimuthal angles characterizing the class $\mathfrak{K}$ of measurement schems provide forms (\ref{Upsilon11}) and~(\ref{Upsilon12}) from equation~(\ref{Upsilon}). The maximal time instant $t_{1,M}$, described by the approximated form~(\ref{t1approxMax}), is obtained from expression (\ref{t1approx}) by maximizing forms  (\ref{Upsilon11}) and~(\ref{Upsilon12}); the latter maximization is provided by the nonselective measurement schemes (\ref{K1max}) and (\ref{K2max}), respectively. Relations (\ref{lomTsimeq1}) and~(\ref{t1scaletime}) are obtained in straightforward manner from the approximated form (\ref{t1approxMax}). This concludes the demonstration of the present results.

\newpage
\ukrainianpart

\title{Динаміка кубіта в моделі з розфазуванням: утворення максимальної початкової когерентності після вимірювання в довільний момент часу}
\author{Ф. Джиральді\refaddr{ label1, label2}}
\addresses{
	\addr{label1} Відділ математики, Міжнародний телематичний університет Унінеттуно, вул. Сан-Мартіно делла Баталья 44, 00185 Рим, Італія
	\addr{label2} Відділ фізики, Школа сільського господарства та природничих наук,
	Університет Квазулу-Наталь, кампус Вествілль, Дурбан 4000, Південна Африка
}

\makeukrtitle

\begin{abstract}
	\tolerance=3000%
		Неселективні вимірювання, що здійснюються на етапі  підготовки початкового стану, визначаються таким чином, щоб величина когерентності системи після вимірювання відтворювалась, принаймні, один раз у процесі часової еволюції когерентності приведеної матриці густини кубіта, який взаємодіє з тепловим резервуаром у моделі з розфазуванням. При омічній взаємодії в низькотемпературному режимі, завдяки виконанню спеціальних вимірювань для неселективної підготовки початкового стану можна досягти того, що в процесі часової еволюції когерентність хоча б раз набуде величини, близької до її максимального початкового значення. Крім того, за низьких температур, шляхом формування спектральної густини омічного типу з експоненційним обрізанням на достатньо низькій частоті та застосування відповідних вимірювань для неселективної підготовки початкового стану, можна забезпечити виникнення такої події (досягнення вказаного значення) щонайбільше один раз у довільно обраний момент часу, який належить до характерного часового масштабу системи. 
	\keywords кубіт, когерентність, неселективне приготування та вимірювання, спектральна густина
	
\end{abstract}

\lastpage
\end{document}